\documentclass[aps,prd,twocolumn,superscriptaddress,groupedaddress,nofootinbib,preprintnumbers]{revtex4}
\usepackage{orcidlink,bm}
\graphicspath{{./fig/}{./png/}}

\usepackage{amsmath} 
\usepackage{amssymb}
\usepackage[anythingbreaks]{breakurl}

\newcommand{\EQ}{\begin{equation}}
\newcommand{\EN}{\end{equation}}
\newcommand{\EQA}{\begin{eqnarray}}
\newcommand{\ENA}{\end{eqnarray}}

\newcommand{\Eq}[1]{Eq.~(\ref{#1})}
\newcommand{\Eqs}[2]{Eqs.~(\ref{#1}) and~(\ref{#2})}
\newcommand{\Eqss}[2]{Eqs.~(\ref{#1})--(\ref{#2})}

\newcommand{\App}[1]{Appendix~\ref{#1}}

\newcommand{\Sec}[1]{Sect.~\ref{#1}}

\newcommand{\Fig}[1]{Fig.~\ref{#1}}
\newcommand{\FFig}[1]{Figure~\ref{#1}}

\newcommand{\FFigs}[2]{Figures~\ref{#1} and \ref{#2}}

\newcommand{\Tab}[1]{Table~\ref{#1}}

\newcommand{\bra}[1]{\langle #1\rangle}

{}
{}

{}
{}

{}
{}
{}
{}
{}
{}
{}
{}
{}
{}
{}
{}
{}
{}

{}

{}

{}
{}
{}

\newcommand{\zzz}{\hat{\mbox{\boldmath $z$}} {}}

\newcommand{\kk}{\bm{k}}

\newcommand{\BB}{\bm{B}}

\newcommand{\JJ}{\bm{J}}

\newcommand{\AAA}{\bm{A}}

\newcommand{\uu}{\bm{u}}

\newcommand{\nab}{{\bm{\nabla}}}

\newcommand{\PPPP}{\mbox{\boldmath ${\sf P}$} {}}

\newcommand{\SSSS}{\mbox{\boldmath ${\sf S}$} {}}

\newcommand{\DD}{{\rm D} {}}

\newcommand{\dd}{{\rm d} {}}

\newcommand{\const}{{\rm const}  {}}

\def\Sp{\mbox{\rm Sp}}

\def\Pm{\mbox{\rm Pr}_{\rm M}}
\def\Rm{\mbox{\rm Re}_{\rm M}}

\def\Rey{\mbox{\rm Re}}

\def\Lu{\mbox{\rm Lu}}

\def\uout{u_{\rm out}}
\def\uin{u_{\rm in}}

\def\CM{C_{\rm M}}

\def\CMTVA{C^{\rm TVA}_{\rm M}}

\def\EEK{{\cal E}_{\rm K}}
\def\EEM{{\cal E}_{\rm M}}

\def\EK{E_{\rm K}}
\def\EM{E_{\rm M}}

\def\cs{c_{\rm s}}

\def\xiT{\xi_{\rm T}}
\def\xiM{\xi_{\rm M}}

\def\vA{v_{\rm A}}

\def\vAz{v_{\rm A0}}

\def\EM{E_{\rm M}}

\def\epsK{\epsilon_{\rm K}}
\def\epsM{\epsilon_{\rm M}}

\def\epsT{\epsilon_{\rm T}}

\def\Brms{B_{\rm rms}}

\def\Jrms{J_{\rm rms}}

\def\urms{u_{\rm rms}}
\def\utva{u_{\rm TVA}}

\def\brms{b_{\rm rms}}

\def\taued{\tau_{\rm edd}}

\def\taualp{\tau_{\alpha}}

\def\taurec{\tau_{\rm rec}}
\def\taurecalf{\tau_{\rm rec}^{\rm A}}
\def\taurecDL{\tau_{\rm rec}^{\rm DL}}

\newcommand{\g}{\,{\rm g}}
\newcommand{\s}{\,{\rm s}}

\newcommand{\cm}{\,{\rm cm}}

\newcommand{\km}{\,{\rm km}}

\newcommand{\kms}{\,{\rm km\,s}^{-1}}

\newcommand{\kpc}{\,{\rm kpc}}
\newcommand{\Mpc}{\,{\rm Mpc}}

\newcommand{\Gyr}{\,{\rm Gyr}}

\begin{document}

\preprint{NORDITA-2026-118}

\title{Turbulent magnetic decay at low Reynolds numbers across cosmic recombination}

\author{Jonathan Schiff\,\orcidlink{0000-0001-7802-0798}}
\email{jonathanschiff@ucsb.edu}
\affiliation{Department of Physics, University of California, Santa Barbara, CA 93106, USA}

\author{Axel Brandenburg\,\orcidlink{0000-0002-7304-021X}}
\email{brandenb@nordita.org}
\affiliation{Nordita, KTH Royal Institute of Technology, Stockholm University, and Uppsala University, Hannes Alfv\'ens v\"ag 12, 10691 Stockholm, Sweden}
\affiliation{The Oskar Klein Centre, Department of Astronomy, Stockholm University, 10691 Stockholm, Sweden}
\affiliation{McWilliams Center for Cosmology \& Department of Physics, Carnegie Mellon University, Pittsburgh, PA 15213, USA}
\affiliation{School of Natural Sciences and Medicine, Ilia State University, 3-5 Cholokashvili Avenue, 0194 Tbilisi, Georgia}

\date{\today}

\begin{abstract}

Primordial magnetic fields (PMFs) evolve through alternating periods of turbulent and viscous magnetohydrodynamics (MHD).
Near the time of recombination, the plasma is in a highly viscous state due to the large drag imposed by free-streaming photons. 
The typical scaling laws derived for the inverse cascade and nonlinear evolution of kinetic and magnetic energy spectra no longer hold. 
In this work, we demonstrate that the conservation of ideal MHD invariants gives rise to new scaling laws and an inverse cascade even in the absence of fully developed turbulent fluid motions.
In 2D nonturbulent MHD, the inverse cascade is accompanied by frequent mergers of magnetic islands.
In this regime, the reconnection rate keeps pace with the delivery of magnetic flux from the merging islands, and the magnetic decay time follows the low Reynolds number analog of an eddy turnover time.
Island merger events produce bursts in the fluid motion and a $k^{-2}$ kinetic energy spectrum.
\end{abstract}
\maketitle

\section{Introduction}

Primordial magnetic fields (PMFs) provide a compelling theoretical possibility capable of explaining a wide range of astrophysical and cosmological observations.
The lack of secondary GeV photons in blazar observations is most naturally explained by intergalactic magnetic fields
permeating the cosmic voids \cite{NV10}.  
Generating magnetic fields astrophysically in the intergalactic medium with sufficient field strengths, coherence scales,
and in particular, volume filling factors necessary to explain these observations remains difficult \cite{Tjemsland+24}, further supporting a primordial origin.
Additionally, recent work demonstrating the ability of PMFs to reduce the Hubble tension \cite{Jedamzik+25} and even reconcile galaxy survey data
without invoking dynamical dark energy \cite{MHJP25} makes PMFs an intriguing candidate with broad explanatory power for a wide range of cosmological and astrophysical data.

Many different generation mechanisms have been considered for PMFs; for a review see \cite{Vachaspati21}. 
One interesting class of generation mechanisms utilizes phase transitions
in either the quark confinement or electroweak phases of the early Universe to produce PMFs.
These causally generated fields necessarily have coherence scales that are subhorizon.
Causality and the divergence-free condition on the magnetic field require that at large scales, the magnetic power spectrum scale as $k^4$ (a Batchelor spectrum) or steeper \cite{DC03}.

Early work on PMFs assumed them to be frozen into the highly conducting plasma \cite{Mtchedlidze+22}.
If that were the case, they would have very small coherence scales today.
In reality, however, PMFs drive turbulent fluid motions through the Lorentz force.
This leads to an inverse cascade in which the decaying comoving magnetic field redistributes its power over larger length scales \cite{BEO96}.
Significant work has gone into understanding the physical nature of the inverse cascade
\cite{Olesen97,CHB01,Banerjee_2004,Campanelli+07,Kahn+13,BKT15,ZBLU19,Bhat+21,HS21,HS23,Zhou+22,BSV23,BNV24,Isochrone26}.

Already well before the time of recombination, the photon mean free path increases and causes the radiative viscosity to increase.
At the same time, the magnetic diffusivity remains very small.
It is therefore expected that the magnetic field distribution becomes frozen into the plasma and that
both forward and inverse turbulent cascades of the magnetic field are suspended.
Thus, the correlation length and the magnetic field strength should stagnate.
One might expect that to happen when the Reynolds number drops below unity, i.e., when viscous forces begin to exceed inertial forces.
However, as we shall show, this may not always be the case, and it is indeed possible to have a modified inverse cascade even in the radiatively damped regime.

The purpose of the present study is to investigate the magnetic field around the time when one expects its evolution to stagnate
and to determine whether and when inverse cascading becomes possible again during the fluid's nonturbulent periods prior to recombination and upon the resumption of turbulence after recombination.

Here we use 2D numerical simulations, which allow us to access a larger dynamic range than in 3D.
Both in 2D and in 3D, inverse cascading is possible, i.e., the entire spectrum shifts both toward lower wave numbers and toward lower spectral energies \cite{BNV24}.
At very small wave numbers, however, the spectral magnetic energy still increases with time.

While the phenomenon of inverse cascading is qualitatively similar in 2D and 3D, there are quantitative differences.
The conservation laws in 2D and 3D are not the same and therefore also the temporal scaling exponents are different and depend on whether or not there is net magnetic helicity \cite{Bra+17}.
However, these differences are now reasonably well understood and we expect that analogous changes of the decay for large
viscosity and large photon drag can be translated from 2D to 3D; see the appendix of Ref.~\cite{Isochrone26}.

We begin by presenting our model in \Sec{OurModel}, along with some preliminary considerations in \Sec{PreliminaryConsiderations}.
We then discuss the resulting scaling exponents for different regimes in \Sec{ScalingExponentsAcrossRegimes}
and the inverse cascading found for our nonturbulent flows in \Sec{InverseCascadingInNonturbulentFlow}.
Finally, we present our conclusions in \Sec{Conclusions}.

\section{Our model}
\label{OurModel}

\subsection{Basic equations}

We model the comoving magnetic field evolution in the early universe by the equations of magnetohydrodynamics (MHD),
where $t$ is the conformal time, which is related to the physical time $t_\mathrm{ph}$ through $t=\int dt_\mathrm{ph}/a$
with $a$ being the scale factor of the universe.
It is well known that in the radiation-dominated universe, the scale factor drops out of the equations
when conformal time and comoving variables are used \cite{BEO96}.

As alluded to above, we perform simulations in Cartesian coordinates $(x,y,z)$ in a 2D domain of size $L^2$.
The magnetic field is assumed to lie entirely in the $xy$ plane and can therefore be written as $\BB=\nab\times(\zzz A_z)$.
The induction equation then reduces to
\begin{equation}
\frac{\DD A_z}{\DD t}=\eta\nabla^2 A_z,
\label{dAdt2D}
\end{equation}
where $\DD/\DD t=\partial/\partial t+\uu\cdot\nab$ is the advection operator,
$\uu$ is the velocity, and $\eta$ is the magnetic diffusivity.
In the limit $\eta\to0$, \Eq{dAdt2D} obeys the conservation of anastrophy,
$I_\mathrm{A} \propto \bra{\rho A_z^2}=\const$ \cite{Fyfe+Montgomery76, Pouquet78, Pouquet93},
where angle brackets denote volume averaging and $\rho$ is the density that obeys the continuity equation,
\begin{equation}
\frac{\DD\ln\rho}{\DD t}=-\nab\cdot\uu.
\label{DlnrhoDt}
\end{equation}
Later we define $I_{\mathrm{A}}$ so that it has the dimensions $[I_\mathrm{A}]=\cm^4\s^{-2}$.
We also solve the momentum equation for $\uu$
\begin{equation}
\frac{\DD\uu}{\DD t}=
\frac{1}{\rho}\left[\JJ\times\BB+\nab\cdot(2\rho\nu\SSSS)\right]
-\cs^2\nab\ln\rho-\alpha\uu,
\label{DuDt}
\end{equation}
where ${\sf S}_{ij}=(\partial_i u_j+\partial_j u_i)/2-\delta_{ij}\nab\cdot\uu/3$
are the components of the rate-of-strain tensor $\SSSS$, $\nu$ is the viscosity,
$\cs$ is the isothermal sound speed, $\JJ=\nab\times\BB/\mu_0$ is the current density,
and $\alpha$ is the photon damping rate in cases when it is included. 
We apply periodic boundary conditions in all directions.
We solve \Eqss{dAdt2D}{DuDt} using the {\sc Pencil Code} \citep{PC}.

\subsection{Diagnostic quantities}
\label{DiagnosticQuantities}

We characterize the magnetic field by its mean energy density $\EEM=\bra{\BB^2}/2\mu_0$ and the magnetic integral scale $\xiM$.
Both $\EEM(t)$ and $\xiM(t)$ can be defined in terms of the magnetic energy spectrum $\EM(k,t)$
such that $\EEM=\int\EM(k,t)\,\dd k$ and $\xiM=\int k^{-1}\EM(k,t)\,\dd k/\EEM$.
Instead of $\EEM(t)$, we often use $\vA(t)$.
Because of mass conservation and since the runs are only weakly compressible, we have $\rho\approx\rho_0$,
so $\vA=\sqrt{2\EEM(t)/\rho_0}$ is a good approximation.
Likewise, we define the rms velocity in terms of the kinetic energy $\EEK(t)$ as $\urms=\sqrt{2\EEK(t)/\rho_0}$.

To see how well the anastrophy is conserved, we also monitor $I_\mathrm{A}(t)$.
Note also that the value of $I_\mathrm{A}$ is of the order of $\vA^2\xiM^2$.
Specifically, Ref.~\cite{Isochrone26} found $I_\mathrm{A}\approx1.5\vA^2\xiM^2$.
We present one 3D run (see \App{2p5D_and_3D}), where the corresponding conserved quantity is expected to be the Hosking integral $I_\mathrm{H}$.
Following Refs.~\cite{HS21,Zhou+22}, we compute it as
\begin{equation}
I_\mathrm{H}=\lim_{k\to0}[(2\pi^2/k^2)\,\Sp(h)],
\end{equation}
where $\Sp(h)$ is the shell-integrated spectrum of the real-space magnetic helicity density, $h\equiv\AAA\cdot\BB$.

The rates of kinetic and magnetic energy dissipation are $\epsK=\bra{2\rho\nu\SSSS^2}$ and $\epsM=\bra{\eta\mu_0\JJ^2}$.
An additional diagnostic is the instantaneous turnover time $\taued(t)=\xiM/\urms$ based on the magnetic integral scale $\xiM(t)$.
Finally, we define the decay timescale of the magnetic field $\tau = \CM\taued$, where $\CM$ is a nondimensional parameter that can in principle be a function of any of the following $\xiM$, $\EEM$, $\alpha$, $\nu$, and $\eta$.

\subsection{Initial conditions}
\label{InitialConditions}

For our initial magnetic energy spectrum, we choose a broken power law such that
$\EM(k)\propto k^n$ for $k<k_0$ and $\EM(k)\propto k^{-5/3}$ for $k>k_0$,
where $k_0\approx\xiM^{-1}(0)$ is the initial peak wave number.
In practice, we do this by giving $A_z$ in Fourier space (indicated by a tilde) as $\tilde{A}_z({\kk})=B_0\, g(\kk) \, S(k)$,
where $g(\kk)$ is the Fourier transform of a $\delta$-correlated vector field with Gaussian fluctuations,
and $k_{0}$ is the initial wavenumber of the energy-carrying eddies.
We use
\begin{equation}
S(k)=\frac{k_{0}^{-1} (k/k_{0})^{(n-3)/2}}
{[1+(k/k_{0})^{2(n+5/3)}]^{1/4}}.
\label{Sfunction}
\end{equation}
In 3D, one often uses $n=4$ as the initial condition for a causal magnetic field \citep{Durrer+98, CHB01, DC03}, which translates to $n=3$ in our 2D case.

\subsection{Control parameters}

Important control parameters are the initial magnetic field parameter $B_0$, the drag parameter $\alpha$, the peak wave number $k_0$, and the lowest wavenumber $k_1=2\pi/L$ of the domain of size $L$.
The resulting Lundquist number is $\Lu\equiv\vA\xiM/\eta$,
the magnetic Reynolds number is $\Rm\equiv\urms\xiM/\eta$,
the (kinetic or ordinary) Reynolds number is $\Rey\equiv\urms\xiM/\nu$,
and the magnetic Prandtl number is $\Pm=\nu/\eta$.
We also define $\Rey_\alpha=\urms/(\alpha\xiM)$ as the Reynolds number that characterizes the drag-limited FSR.

\subsection{Regimes of interest}

After neutrino decoupling, $T \lesssim 1 \text{MeV}$, Thomson scattering is the relevant process which determines the evolution of the plasma. 
The photon's mean free path due to Thomson scattering is $\ell_{\gamma} = (an_e\sigma_T)^{-1}$, where $n_e$ is the free electron number density and $\sigma_T$ is the Thomson cross-section. 
Modes with wave numbers $k$ which satisfy $k\ell_\gamma < 1$
are said to be in the tight-coupling regime (TCR) and modes which satisfy $k\ell_\gamma > 1$
are said to be in the free-streaming regime (FSR).

In the TCR, Thomson scattering keeps the baryon-photon fluid tightly coupled 
with both components contributing to the fluid inertia.
Their mutual coupling leads to photon diffusion damping the fluid motions.
This gives rise to a radiative viscosity $\nu = c\ell_\gamma/15$ \cite{Weinberg71}. 
In the TCR, the effective sound speed is given by $\cs=c/\sqrt{3}$, where $c$ is the speed of light.
It is very large compared to the speed of turbulent motions $(\vA \ll \cs)$, and therefore the plasma is nearly incompressible.

At early times, particularly prior to $e^{\pm}$ annihilation $(T \gtrsim 20 \text{ keV})$, the radiative viscosity is small due to the short mean free path of the photons giving rise to turbulent fluid flow with $\Rey \gg 1$.
As $\ell_\gamma$ increases, eventually $\Rey \lesssim 1$ and the fluid ceases to be turbulent. 
The low-$\Rey$ TCR evolution, which we investigate and discuss further below, proceeds until the fluid transitions to the FSR.

In the FSR, the photons no longer participate in the fluid's motion, and instead provide a frictional drag on the baryon fluid of the form $-\alpha \bm{u}$, where $\bm{u}$ is the fluid's velocity and 
$\alpha = 4a_\gamma T_\gamma^4 /(3\rho_\mathrm{b}c\ell_{\gamma})$ is the free-streaming drag, with $a_\gamma$ being the radiation constant, $T_\gamma$ the photon temperature, and $\rho_\mathrm{b}$ the baryon density \cite{JKO98}.
Since the photons decouple from the fluid motion in the FSR, the speed of sound is now set by baryonic thermal motion which is much smaller than $c/\sqrt{3}$ and the fluid can become compressible.
We often refer to the flow in the FSR as drag-limited, since before recombination $\alpha$ is very large and maintains fluid flows of $\Rey_\alpha \ll 1$.

\begin{figure}[t!]\begin{center}
\includegraphics[width=\columnwidth]{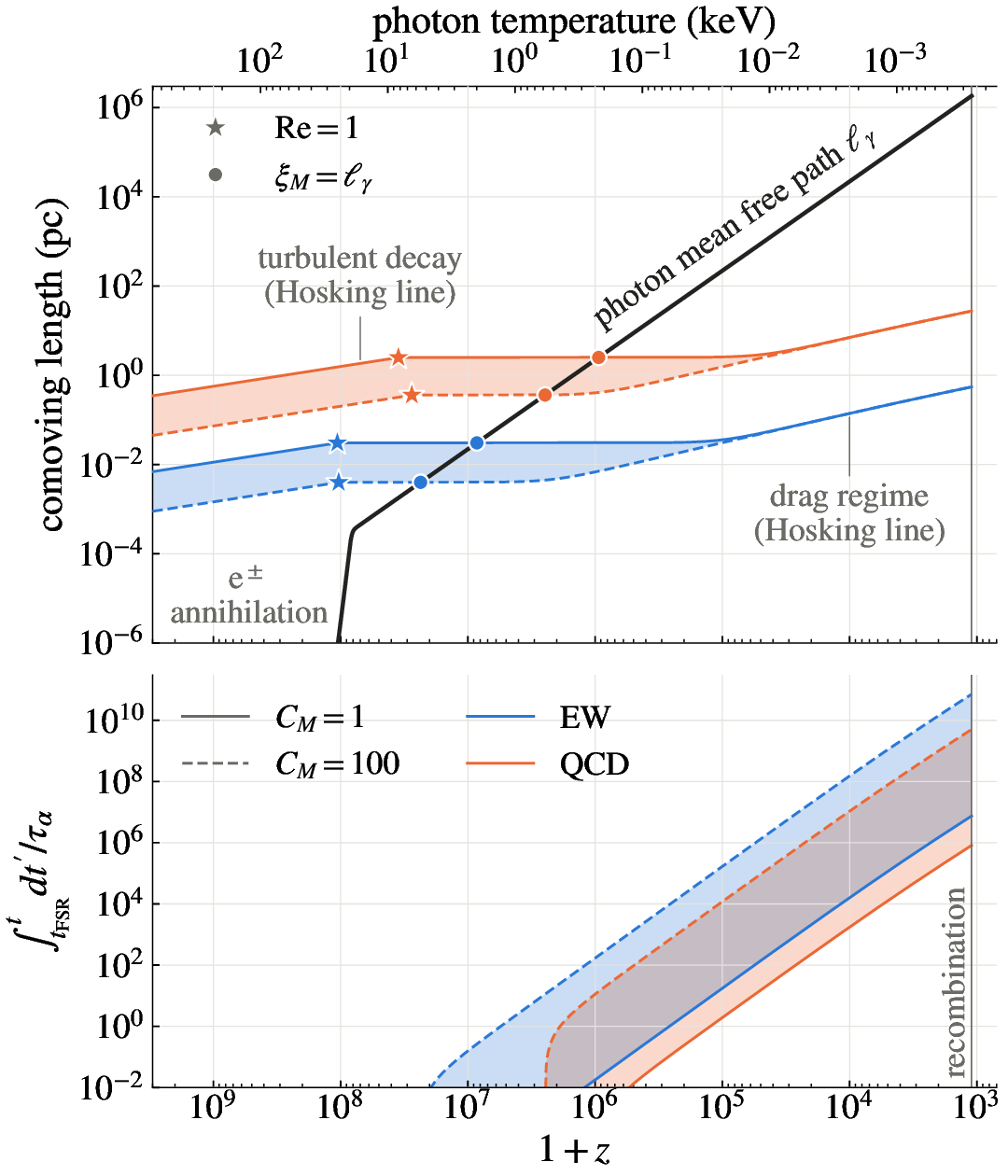}
\end{center}\caption[]{
Evolution for causally generated nonhelical fields. 
At genesis, fields are taken to have a coherence scale of $0.01$ times the Hubble radius and an energy density that is $0.01$ times the radiation energy density. 
(Top) Magnetic integral scale $\xiM$ across regimes, and (bottom) number of elapsed turnover times in the FSR.
The decay timescale in each regime is set by $\tau = \CM \xiM/\urms$.
Throughout, the scaling is assumed to be given by the conservation of the Hosking integral $I_H \propto \EEM^2\xiM^5$ \cite{HS21,HS23}.
}\label{lambda_ell_s}\end{figure}

We can now describe the following qualitative evolutionary history of the primordial plasma prior to recombination, which is described in detail in Ref.~\cite{Banerjee_2004}. 
At early times, $\ell_\gamma$ is very short so that the fluid is in the TCR and turbulent. 
As $\ell_\gamma$ grows with cosmic time, $\Rey$ falls and turbulence eventually ceases in the TCR. 
The fluid then transitions to the FSR, where it remains in the low $\Rey_\alpha$ regime. 
In the FSR, the baryon fluid loses the large pressure support from the now decoupled photons and can then become strongly compressible. 
This schematic evolution is shown in the top panel of \Fig{lambda_ell_s}.
The bottom panel shows the number of turnover times the field experiences in the FSR. 
The relevance of this timescale in determining the evolution of nonhelical fields in the FSR is a central point to the present paper and discussed in more detail below. 

\subsection{Terminal velocity approximation (TVA)}
\label{TVA}

In cases with $\alpha\neq0$, we sometimes consider the terminal velocity approximation (TVA).
This means that we ignore pressure, viscous, and inertial terms in \Eq{DuDt} and compute the velocity as $\uu=\JJ\times\BB/\alpha\rho_0$.
Here, $\rho_0=\bra{\rho}$ is the volume averaged density, which is a constant because of mass conservation.

Under the TVA, the system is governed by \Eq{dAdt2D} only, which then becomes
\begin{equation}
\frac{\partial A_z}{\partial t}=(\eta+\BB^2/\alpha\mu_0\rho_0)\nabla^2 A_z.
\label{dAdt2Dambi}
\end{equation}
This shows that the $\alpha$ term enhances the effective magnetic diffusivity.
In studies of the interstellar medium, the $\alpha$ term under the TVA is called ambipolar diffusion \cite{Mestel+Spitzer57,Ambi62}.

\subsection{Types of simulations}
\label{TypesOFsims}

We present two types of simulations. 
First we use simulations with a realistic temporal variation of $\ell_\gamma$ as a function of scale factor,
which leads to a rapid increase of $\nu(t)$ when $a(t)>10^{-8}$ and then to a quadratic increase with $a$ and $t$ for larger values.
The scale factor has been obtained by integrating the $\Lambda$CDM model with realistic parameters
using a fractional radiation energy density of $10^{-4}$, a fractional dark energy contribution of 0.73,
and a Hubble parameter of $72\kms\Mpc^{-1}$.
Second, we use idealized simulations with constant values of $\nu$ and/or $\alpha$.
In the first case, $\cs$ is very large ($173,000\kms$) and therefore the motions are nearly incompressible.
For simplicity, instead of assuming strict incompressibility, we assume $\cs$ to be $10^5$ times smaller
in order to prevent the time step from being too short.
This is a good approximation because the resulting motions are still nearly incompressible.

For the first type of simulations, we start the simulation at $a=2\times10^{-9}$ (corresponding to a redshift of $5\times10^8$)
and use $k_1=10^4\kpc^{-1}$ and $k_0=3\times10^5\kpc^{-1}$.
We use a constant comoving density of $\rho_0=4.645\times10^{-34}\g\cm^{-3}$.
This run is referred to as Run~A in \Tab{Tsummary}.

For the second type of simulations, we set the sound speed to unity.
We also fix the value of $k_1$, which then also fixes the units of other physical parameters:
$\cs/k_1$ are the units of $\nu$ and $\eta$, while $\cs k_1$ are the units of $\alpha$.
Except for Runs~B1--B3, where $k_1=0.2$, we set $k_1=1$.

\section{Preliminary considerations}
\label{PreliminaryConsiderations}

We consider three cases: (i) the TCR where $\nu(t)$ is time dependent and evolves quickly during $e^\pm$ annihilation ($20 \text{ keV} \lesssim T \lesssim 1 \text{ MeV}$)
and then evolves with the cosmological expansion until recombination, i.e., $\nu(t)\propto a^2\propto t^2$,
(ii) $\nu$ is large but assumed constant, and
(iii) $\alpha$ is large, and again assumed constant, but with $\nu$ being small.
We begin by discussing the physics of inverse cascading.

\subsection{Physics of inverse cascading}
\label{InverseCascading}

Turbulent decay is believed to be governed by a specific conservation law \cite{BK17}.
In the present case of 2D turbulence, the conserved quantity is the anastrophy.
Using Alfv\'en units, i.e., by defining the anastrophy as
\begin{equation}
I_\mathrm{A}=\bra{\rho A_z^2}/\mu_0\rho_0^2,
\end{equation}
it has the dimensions $[I_\mathrm{A}]=\cm^4\s^{-2}$ in cgs units,
or $\kpc^2\km^{2}\s^{-2}$ in units where time is measured in Gyr (within 2\%).

When we say the decay is governed by $I_\mathrm{A}$, we mean that the decay is different for different values of $I_\mathrm{A}$.
Making the ansatz $\xiM(t)\propto I_\mathrm{A}^a t^b$, where $a$ and $b$ are unknown exponents, we obtain on dimensional grounds $a=1/4$ and $b=1/2$.
A similar argument can also be used for the Alfv\'en speed $\vA(t)$.
We thus obtain \cite{Isochrone26}
\begin{eqnarray}
\xiM(t)&\approx& C_\xi I_\mathrm{A}^{1/4}\,\left(t_0+t\right)^{1/2},
\label{xiM}\\
\vA(t)&\approx& C_{\vA} I_\mathrm{A}^{1/4}\,\left(t_0+t\right)^{-1/2},
\label{EEM}
\end{eqnarray}
where $t_0$ is a suitable offset time \cite{Isochrone26}, while $C_\xi$ and $C_{\vA}$ are nondimensional coefficients; see \App{2p5D_and_3D} for the corresponding decay laws in 3D,
when either the magnetic helicity is finite and conserved \cite{BM99,Hatori84} or the net magnetic helicity vanishes and the Hosking integral is conserved \cite{HS21, Zhou+22}.
This is also assumed in \Fig{lambda_ell_s}, where we sketch the evolution of various length scales and time scales as a function of redshift $z$.
The corresponding evolution of $\xiM(t)$ is here referred to as the Hosking line.

\begin{table*}[t!]\caption{
Summary of the runs.
For Run~A, $\nu$ and $\eta$ are given in $\kpc\kms$, $k_1$ is given in $\kpc^{-1}$ and $\max(t)$ is given in $\Gyr$.
For the other runs, $k_1$ sets the dimensions of the other quantities, as discussed in the text.
For Run~A, $\nu$ and $\Rey$ vary in the range given.
}\vspace{12pt}\centerline{\begin{tabular}{lccccccccc}
Run & $k_1$ & $k_0/k_1$ & $\nu$ & $\eta$ & $\alpha$ & resolution & $\Lu$ & $\Rey$ & $\max(t)$ \\
\hline
 A  & $10^4$ &  30 & $10^{-11}\to0.1$ &    $10^{-11}$    &     0      & $ 512^2$ & $2.7\times10^7$ &  $0\to9\times10^6$  & $1.7\times10^{-5}$ \\
 B1 &  $0.2$ & 500 & $1\times10^{-3}$ & $5\times10^{-7}$ &     0      & $2048^2$ & $6.4\times10^3$ &         0.6         & $9.9\times10^4$ \\
 B2 &  $0.2$ & 500 & $2\times10^{-3}$ & $1\times10^{-6}$ &     0      & $2048^2$ & $3.2\times10^3$ &         0.24        & $6.7\times10^4$ \\
 B3 &  $0.2$ & 500 & $4\times10^{-3}$ & $2\times10^{-6}$ &     0      & $2048^2$ & $1.6\times10^3$ &         0.10        & $7.1\times10^3$ \\
 C1 &    1   & 200 & $5\times10^{-9}$ & $5\times10^{-9}$ &   $10$     & $2048^2$ & $9.1\times10^4$ &   $2.5\times10^2$   & $1.2\times10^4$ \\
 C2 &    1   & 200 & $5\times10^{-9}$ & $5\times10^{-9}$ &   $10^2$   & $2048^2$ & $8.7\times10^4$ &   $5.2\times10^1$   & $2.4\times10^4$ \\
 C3 &    1   & 200 & $5\times10^{-9}$ & $5\times10^{-9}$ &   $10^3$   & $2048^2$ & $7.8\times10^4$ &   $1.7\times10^1$   & $1.7\times10^4$ \\
C3$'$&   1   & 200 & $5\times10^{-9}$ & $5\times10^{-9}$ & $10^3\to0$ & $2048^2$ & $8.2\times10^4$ & $0\to3.7\times10^4$ & $1.03\times10^4$ \\
 D1 &    1   &  20 & $5\times10^{-9}$ & $5\times10^{-9}$ &   $10$     & $4096^2$ & $2.9\times10^6$ &  $8.0\times10^3$  & $7.2\times10^3$ \\
 D2 &    1   &  20 & $2\times10^{-8}$ & $2\times10^{-8}$ &   $10$     & $4096^2$ & $7.3\times10^5$ &  $1.9\times10^3$  & $8.6\times10^3$ \\
 D3 &    1   &  20 & $1\times10^{-7}$ & $1\times10^{-7}$ &   $10$     & $4096^2$ & $1.5\times10^5$ &  $4.5\times10^2$  & $5.4\times10^3$ \\
 D4 &    1   &  20 & $5\times10^{-7}$ & $5\times10^{-7}$ &   $10$     & $4096^2$ & $2.9\times10^4$ &  $8.7\times10^1$  & $5.5\times10^3$ \\
 E  &    1   &  50 & $5\times10^{-8}$ & $5\times10^{-8}$ &   $10^3$   & $ 512^3$ & $8.8\times10^4$ &  $6.6\times10^1$  & $2.5\times10^3$ \\
\label{Tsummary}\end{tabular}}\end{table*}

\subsection{Inverse cascading in the FSR}
\label{InvCascinFSR}

\subsubsection{Modified decay law}

We have seen from \Eq{dAdt2Dambi} that for large values of $\BB^2/\alpha\mu_0\rho_0$,
this term in \Eq{dAdt2Dambi}, which corresponds to ambipolar diffusion, can exceed the microphysical value $\eta$.
While this can potentially render the approximate anastrophy conservation invalid, there is also a possibility that for not too large values,
the conservation law from \Sec{InverseCascading} is modified.
This will be relevant in some of the cases studied below.
When $\eta\ll\BB^2/\alpha\mu_0\rho_0$, we can drop the subdominant Ohmic dissipation term $\epsM$, so the evolution equation for the mean magnetic energy density becomes
\begin{equation}
\frac{d}{dt}\bra{\BB^2/2\mu_0}=-\bra{\uu \cdot (\JJ \times \BB)}. 
\end{equation}
We can now use the TVA to rewrite this term. 
This time however, we do not drop the pressure term in the momentum equation so that we now have $\alpha\uu = (\JJ \times \BB)/\rho_0 - \cs^2\nab\ln\rho $.
For simplicity, we restrict ourselves to the incompressible case, which means that the pressure term balances the divergence of the Lorentz force and the velocity is only driven by its solenoidal component,
i.e., $\alpha\uu = \PPPP[(\JJ \times \BB)]/\rho_0$, where $\PPPP$ is a projection operator onto the solenoidal component of the Lorentz force.
In a compressible flow, $\PPPP$ is instead the projection onto the portion of the Lorentz force that is unbalanced by pressure.

If pressure is neglected, we have
\begin{equation}
\frac{d}{dt}\bra{\BB^2/2\mu_0}=-\bra{(\JJ\times\BB)^2}/\alpha\rho_0.
\label{dEEMdt}
\end{equation}
In our strictly 2D cases, we can approximate
\begin{equation}
\bra{(\JJ\times\BB)^2}/\alpha\rho_0^2\approx\vA^4/\alpha\epsT^2\xiM^2\approx\vA^6/\alpha\epsT^2 I_\mathrm{A},
\label{JxB2}
\end{equation}
where we have used $\bra{(\JJ\times\BB)^2}/\rho_0^2\approx\vA^4/\xiT^2$ 
with $\xiT=\Brms/\mu_0\Jrms$ being the magnetic Taylor microscale
which, in turn, can be approximated to be a fraction $\epsT$ of $\xiM$.
Furthermore, we have assumed that $I_\mathrm{A}\approx\vA^2\xiM^2$ is conserved.
Integrating \Eq{dEEMdt} for $\rho\approx\rho_0$ then yields (see \App{alpHosking} for the analogous case with the Hosking integral being conserved)
\begin{equation}
\vA(t)\approx (\alpha\epsT^2 I_\mathrm{A})^{1/4}\,\left(t_0+t\right)^{-1/4},
\label{EEM1/4}
\end{equation}
where $t_0=\alpha\epsT^2 I_\mathrm{A}/\vAz^4$.
Note the exponent $1/4$ compared to $1/2$ in \Eq{EEM}.
Conversely, using $\xiM\approx I_\mathrm{A}^{1/2}/\vA$, we find
\begin{equation}
\xiM(t)\approx (I_\mathrm{A}/\alpha\epsT^2)^{1/4}\,\left(t_0+t\right)^{1/4}.
\label{xiM1/4}
\end{equation}
The exponents $1/4$ in \Eqs{EEM1/4}{xiM1/4} are novel and the validity will be confirmed in the present work.

The exponent of $1/4$ was obtained under the assumption that the pressure can be ignored in the TVA.
However, since the velocity is driven only by the part of the Lorentz force that is not balanced by the pressure gradient, we can instead write $\CMTVA\urms = \utva \sim \vA^2/\alpha\xiM$.
$\CMTVA$ is then the fraction of the Lorentz force that is not balanced by pressure measured in units of $\vA^2/\xiM$.

Only for constant $\CMTVA$ do we recover $b = 1/4$ for the scaling exponent defined in \Sec{InverseCascading}.
However, as we discuss below, if reconnection sets the decay time for the magnetic field, a different scaling exponent is expected implying a nonconstant $\CMTVA$. 
The definition of the $\CMTVA$ factor is analogous to that in ordinary (Alfv\'enic) decaying MHD turbulence, where it grows with $\Lu$ for small values of $\Lu$ and saturates for larger values \cite{BNV24}.
Whether or not this is also true with terminal velocity fluid flow is unclear and investigated below.

\subsubsection{Waiting for a turnover time}

Following Refs.~\cite{HS23, BNV24}, we define the magnetic energy's decay timescale $\tau^{-1} = -d\ln \EEM/dt$. 
The preceding results show that when $\CMTVA$ is constant, $\tau \propto \tau_\alpha = \alpha \xiM^2/\vA^2$, where
$\tau_\alpha$ is the eddy-turnover time evaluated at $\xi=\xiM$ and $\urms = \utva$.
In hydrodynamic turbulence, at any time $t$, the largest turbulent structures that can grow by inverse cascading or degenerate by direct cascading are given by $t \gtrsim \taued$. 
Similarly, for the highly viscous and nonturbulent fluid motion in the FSR, $\tau_\alpha$ sets the characteristic timescale that it takes for a magnetic structure of size $\xiM$ to be advected by fluid motion.

\Eqs{EEM1/4}{xiM1/4} suggest that there is an offset or transient time $t_0$ for which the magnetic energy and integral scale do not appreciably evolve. 
Only for times $t > t_0$ will they evolve according to the expected power laws. 
We can relate this to an eddy turnover time and a magnetic decay time scale. 
First, we rewrite \Eq{xiM1/4} as
\begin{equation}
    \begin{split}
        \xiM(t) &= \xiM(0)(1+t/t_0)^{1/4}\\
        &= u_\xi(t)(t+t_0).
    \end{split}
\end{equation}
Here, $u_\xi(t)$ is the velocity with which a magnetic structure of size $\xiM(t)$ is processed.
Equating these two expressions, we see that $t_0 = \xi_M(0)/u_\xi(0)$. 
That is, the transient period lasts for the amount of time that it takes to process a magnetic structure the size of the initial integral scale.
Identifying $u_\xi(0)$ with $\utva$ for the case of constant $\CMTVA$, we find $t_0 \sim \tau_\alpha$.
We therefore see that for $t \lesssim \tau_\alpha$, not enough time has elapsed for the initial magnetic integral scale to be processed by the terminal velocity fluid motion.

\subsubsection{Decay Timescales and Reconnection}

We now consider how reconnection might complicate the assumption that $\CMTVA$ is a constant.
Refs.~\cite{ZBLU19, HS21, HS23} propose that $\tau$ is set by the reconnection time $\taurec = \xiM/\uin$, where $\uin$ is the inflow velocity to the current sheet. 
The reconnection is typically assumed to take place in either the (slow) Sweet--Parker regime or (fast) plasmoid regime depending on the value of $\Rm$ along the reconnecting current sheet.
Using the continuity and momentum equations together with Ohm's law in the reconnecting region, $\uin$ can be related to the outflow velocity along the current sheet $\uout$.
We denote the Alfv\'enic (drag-limited) reconnection timescale by $\taurecalf (\taurecDL)$.
The two reconnection times are given by \cite{HS23, Uch25}
\begin{equation}
    \begin{split}
        &\taurecalf = (1 + \Pm)^{1/2}\min\left\{\sqrt{\Rm(\uout)}, \sqrt{\Rm^\mathrm{c}}\right\} \frac{\xiM}{\vA},\\
        &\taurecDL = \min\left\{\sqrt{\Rm(\uout)}, \sqrt{\Rm^\mathrm{c}}\right\} \taualp,
    \end{split}
\end{equation}
where $\Rm(\uout) = \uout \xiM/\eta$ is the magnetic Reynolds number evaluated for the outflow velocity and $\Rm^\mathrm{c} \approx 10^4$ is the critical value
at which reconnection no longer occurs in the Sweet--Parker regime and instead takes place in the plasmoid regime. 
For the viscosity-corrected Alfv\'enic outflows of Ref.~\cite{HS23}, $\Rm(\uout) = \Lu/\sqrt{1+\Pm}$.
For drag-limited outflows, we substitute the TVA for $\uout$ to find $\Rm(\uout) = \vA^2/(\alpha \eta)$.
Ref.~\cite{KB26} found that for Alfv\'enic outflows, $\taurecalf$ does not show the expected $\Pm^{1/2}$ dependence in the plasmoid reconnection regime.

Ref.~\cite{HS23} notes that during the FSR, the timescale which sets the inflow velocity to the current sheet is approximately $\tau_\alpha$, which can in principle be longer than the reconnection time.
They therefore propose that the true decay timescale should be given by $\tau = \max\{\taurec,\taualp\}$.

Using this to set the decay timescale,
writing $\dot{\xi}_{\rm M} \sim \xiM/\tau$, and setting $\xiM \propto \vA^{-1}$ from anastrophy conservation,
we can now list the predicted scaling exponents for various reconnection regimes. 
For Alfv\'enic outflows with $\taualp < \taurec$, $b = 1/2$ for both slow and fast reconnection.
For drag-limited outflows with $\taualp < \taurec$, $b = 1/3 \; (1/4)$ for slow (fast) reconnection.
For $\taualp > \taurec$, we recover our results from the previous sections that $b = 1/4$.
$\CMTVA$ is therefore only constant if $\tau_\alpha >\taurec$ or if reconnection takes place in the fast reconnection regime with drag-limited outflows. 
Finally, we note that if reconnection sets the decay timescale, it must also set the duration of the transient period $t_0$.

In the discussion that follows, we consider which, if any, of the above timescales is the appropriate one for MHD simulations with an $\alpha$ drag. 
To do so, we utilize the notion of merging islands as in Ref.~\cite{ZBLU19}. 
This will also help clarify the relationship between reconnection and the assumptions made that led us to initially finding $\tau \sim \tau_\alpha$.

\begin{figure*}[t!]\begin{center}
\includegraphics[width=\textwidth]{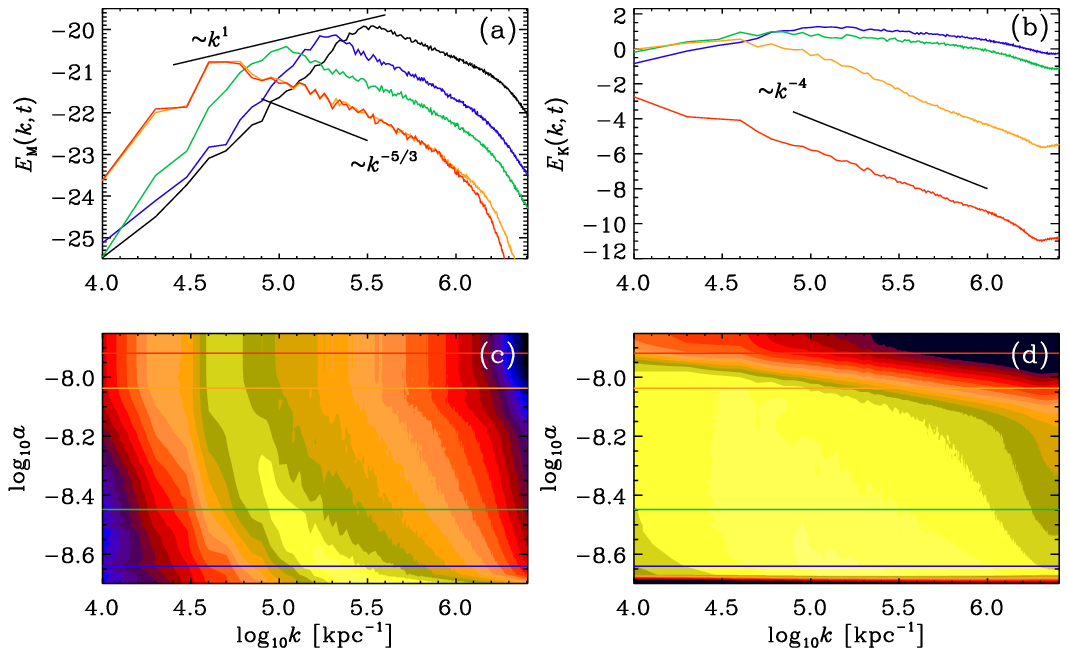}
\end{center}\caption{
(a) Magnetic energy spectra and (b) kinetic energy spectra for Run~A at five times with
$\log_{10} a=-8.70$, $-8.64$, $-8.45$, $-8.04$, and $-7.92$,
along with a 2D representation of $\EM(k,t)$ and $\EK(k,t)$ in the $\log_{10} a$ vs.\ $\log_{10} k$ plane.
}\label{pinvcasc}\end{figure*}

\subsection{Analogous application to the viscous regime}

One might wonder whether something like the TVA could also be applied if $\nu$ is large and we balance
$\JJ\times\BB$ with $\nu\rho\uu/\xiM^2$.
However, because of the presence of the $\xiM^2$ factor on the right-hand side of this equation, we recover again the $1/2$ scaling
of \Eq{EEM}, except that now 
the prefactor becomes $(\nu\epsT^2/2)^{1/2}$ and $t_0=\nu\epsT^2/2\vAz^2$, and thus both are unrelated to $I_\mathrm{A}$.

\section{Scaling exponents across regimes}
\label{ScalingExponentsAcrossRegimes}

We consider three types of numerical experiments;
one where the viscosity grows with time in an approximately realistic way, and then two idealized simulations 
where either the viscosity or the photon damping is kept constant at a large value.
A summary of these runs is presented in \Tab{Tsummary}.

\subsection{Realistic growth of the viscosity}

We now present simulations with a realistic dependence of $\ell_\gamma$ on $a(t)$, as described in \Sec{TypesOFsims}.
Since we work with conformal time, we have $a(t)\propto t$.
Our simulations begin with $a=2\times10^{-9}\approx10^{-8.7}$ and have a peak at $k\approx10^{5.5} \kpc^{-1}$; see \Fig{pinvcasc}.

As time goes on, the peak moves towards smaller $k$ and lower spectral magnetic energy
in a way that is expected from 2D simulations; see, e.g., Ref.~\cite{BNV24}.
The kinetic energy spectrum initially also follows a similar trend with a peak moving towards smaller $k$,
but eventually the spectral kinetic energy drops with a steep spectrum at high $k$.
It develops a $k^{-4}$ spectrum, 
which is familiar in situations with a large value of $\Pm$ and was called the new regime of turbulence \cite{Cho+02}.

From the 2D representation of $\EM(k,t)$ in $\log_{10}a$ vs.\ $\log_{10}k$, we see that at around $a=10^{-8.3}$,
the inverse cascading stops and the magnetic energy spectrum becomes stagnant.
At that time, however, the spectral kinetic energy still continues to decline, but now also at smaller values of $k$.
This is caused by the large viscosity, which then also begins to strongly affect the length of the time step ($\delta t<0.1\delta x^2/\nu$).

The magnetic energy spectrum remains frozen-in, i.e., it has the same shape as it had at the end of the less viscous phase.
In particular, it has an inertial range proportional to $k^{-5/3}$, suggesting the presence of an ordinary forward cascade.

\begin{figure}[t!]\begin{center}
\includegraphics[width=\columnwidth]{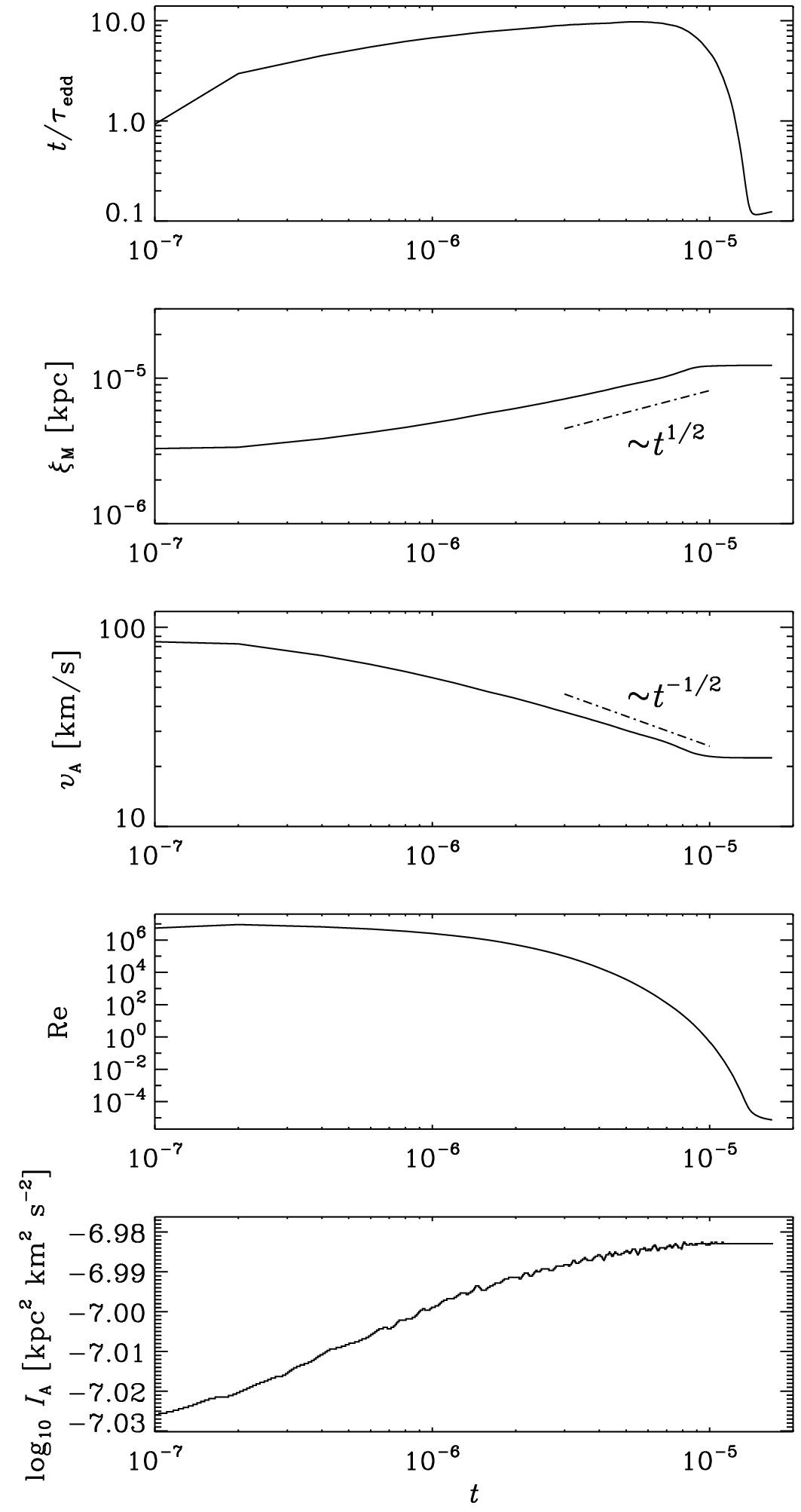}
\end{center}\caption[]{
$t/\taued(t)$, $\xiM(t)$, $\vA(t)$, $\Rey(t)$, and $I_{\mathrm{A}}(t)$ 
for Run~A with time-dependent $\nu$ using $\tau=\xiM/\urms$.
}\label{fig:pcomp_tau_nu}\end{figure}

In \Fig{fig:pcomp_tau_nu}, we plot the time dependences of $t/\taued(t)$, $\xiM(t)$, $\vA(t)$, $\Rey(t)$, and $I_\mathrm{A}(t)$.
We see that $t/\taued(t)$ reaches values around 10, but then drops sharply below unity when the spectra become stagnant and
$\xiM(t)$ and $\vA(t)$ stop evolving.
This also agrees with the time when $\Rey(t)$ becomes very small.
Note also that $I_\mathrm{A}(t)$ is well conserved, i.e., it hardly varies at all.

\begin{figure}[t!]\begin{center}
\includegraphics[width=\columnwidth]{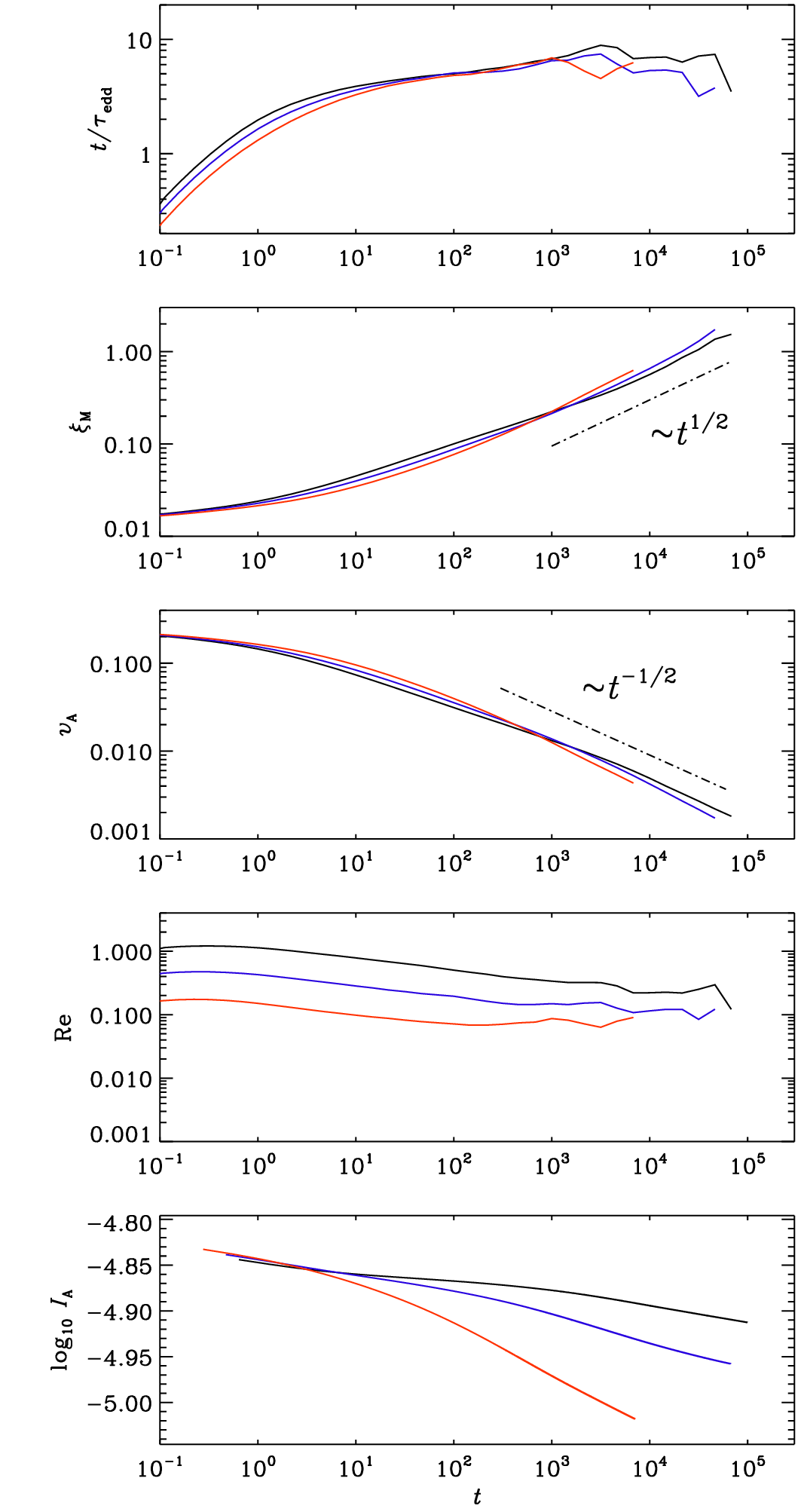}
\end{center}\caption[]{
Similarly to \Fig{fig:pcomp_tau_nu}, but for Runs~B1--B3 with
$\eta=2\times10^{-6}$ (red), $10^{-6}$ (blue), and $5\times10^{-7}$ (black),
and $\Pm=2000$ in all cases.
}\label{fig:pcomp_tau_nu2}\end{figure}

\subsection{TCR with constant viscosity}

In \Fig{pinvcasc}, we have seen no evidence for a turbulent cascade when $\nu$ has become large.
However, with the evidence at hand, we cannot tell whether this is caused by $\Rey(t)$ being too small or whether there was not
enough time to develop eddies larger than the present eddy size, because also $t/\taued$ is now very small.
To disentangle these two possibilities, we now present idealized simulations with a constant but small value of $\nu$.
Such a case is shown in \Fig{fig:pcomp_tau_nu2}.
We now clearly see that the standard scaling with $\xiM\propto t^{1/2}$ and $\vA\propto t^{-1/2}$ is still possible even though
$\Rey$ has now dropped well below unity.

From \Fig{pinvcasc}, we see that $\EK(k,t)$ drops significantly during the last two times when $\EM(k,t)$ is already stagnant.
This happens when $\EK(k,t)$ drops at the smallest wave numbers in the domain.

\subsection{FSR with constant photon damping}

\begin{figure}[t!]\begin{center}
\includegraphics[width=\columnwidth]{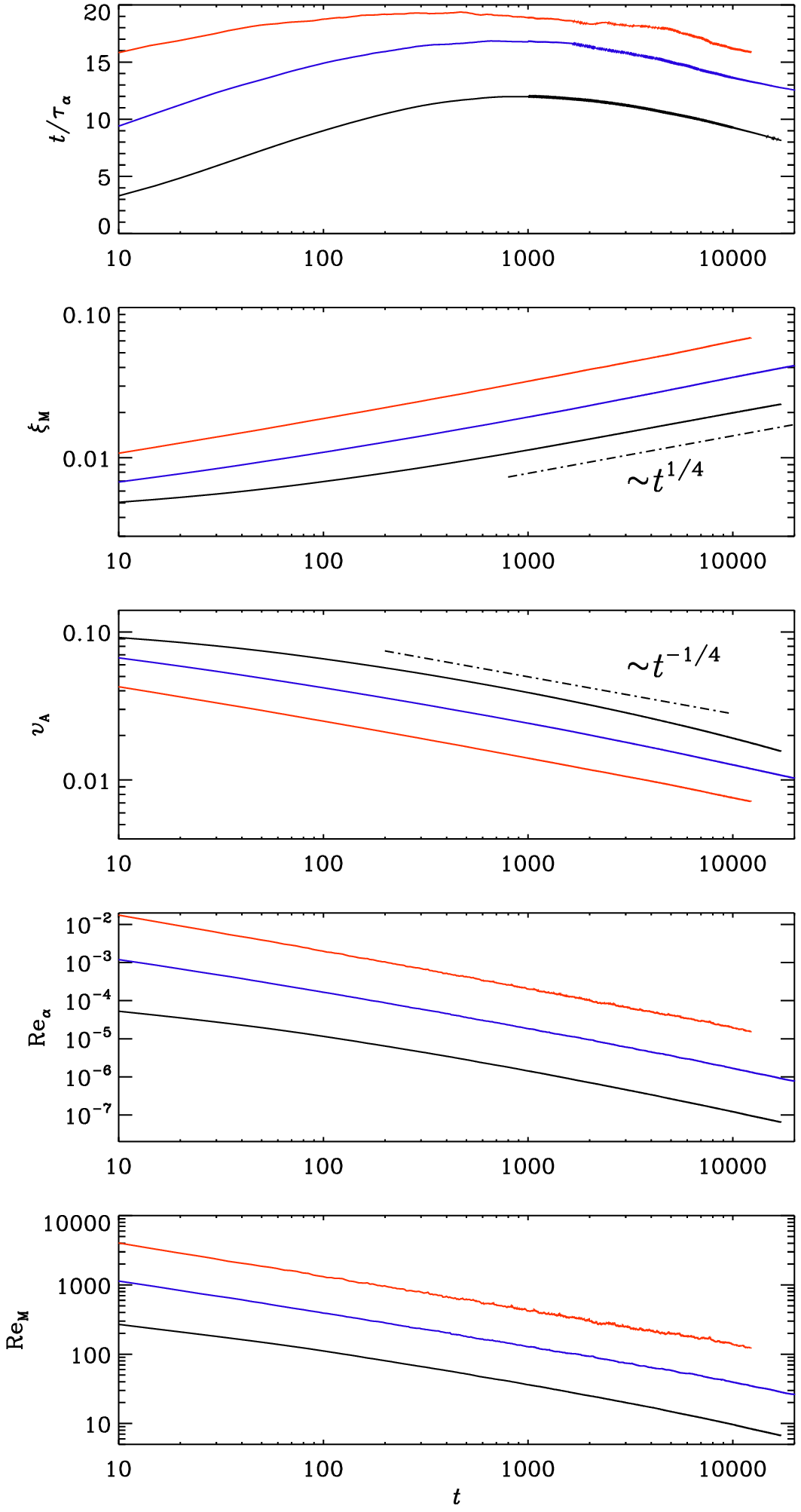}
\end{center}\caption[]{
$t/\tau_\alpha(t)$, $\xiM(t)$, $\vA(t)$, $\Rey_\alpha(t)$, and $\Rm(t)$ for $\alpha=10$ (red), $\alpha=10^2$ (blue), and $\alpha=10^3$ (black) for Runs~C1--C3.
At an early time, the value of $\brms$ is around $10^{-2}$ for all runs,
and $\urms$ is around $10^{-4}$, but then becomes smaller for the runs with larger $\alpha$.
}\label{fig:pcomp_tau}\end{figure}

We now investigate the analogous case of a constant but large value of $\alpha$.
The results are summarized in \Fig{fig:pcomp_tau}.
Here, we consider the values $\alpha=10$, 100, and 1000.
This time, we see the emergence of a shallower scaling with $\xiM\propto t^{1/4}$ and $\vA\propto t^{-1/4}$.

\section{Inverse cascading in nonturbulent flow}
\label{InverseCascadingInNonturbulentFlow}

Both TCR and FSR runs demonstrate that the inverse cascade can proceed even at low Reynolds number. 
After a transient period $t_0$ which is approximately given by $\taued$, both low Reynolds number simulations show a return to the inverse cascade scaling laws predicted by anastrophy conservation, with the decay timescale proportional to $\taued$ and the velocity given by $\utva$.
To understand the growth of the integral scale, we adopt the picture of island mergers put forth in Ref.~\cite{ZBLU19}. 
While the basic mechanism in which magnetic structures grow by small magnetic islands merging to form larger ones is the same as in Ref.~\cite{ZBLU19}, the reconnection regime, and consequently the scaling laws are distinct from the turbulent case considered in that work. 

\begin{figure*}[t!]\begin{center}
\includegraphics[width=\textwidth]{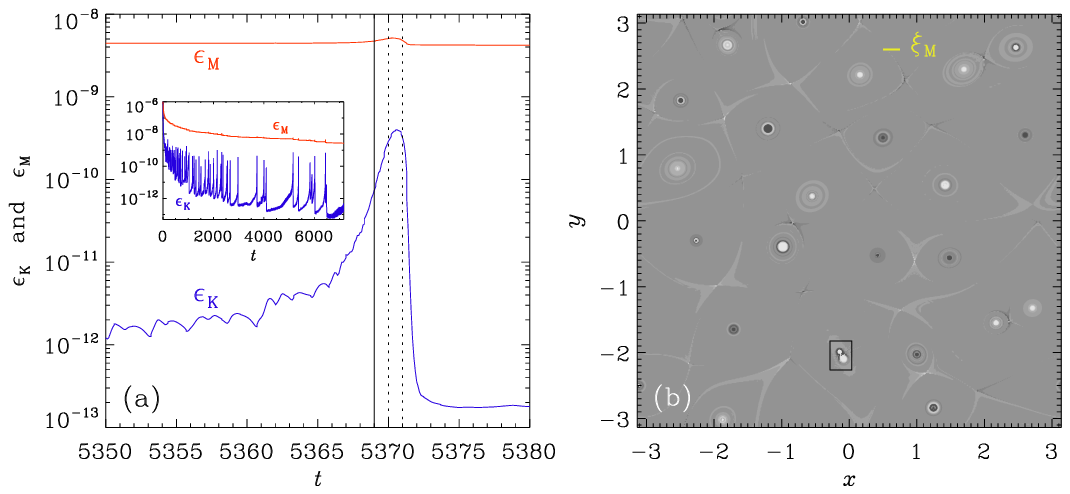}
\end{center}\caption{
(a) Kinetic and magnetic energy dissipation, $\epsK$ and $\epsM$, around the time of
a merger event for Run~D1 in the interval $5350\leq t\leq5380$, and a snapshot of $J_z$
for the same run shortly before a merger at $t=5369$ marked by the black frame near $(x,y)=(0,-2)$.
The size of individual islands is small compared with the integral scale $\xiM$ at that time (marked by a yellow bar) in panel (b).
}\label{p512_com}\end{figure*}

\begin{figure*}[t!]\begin{center}
\includegraphics[width=\textwidth]{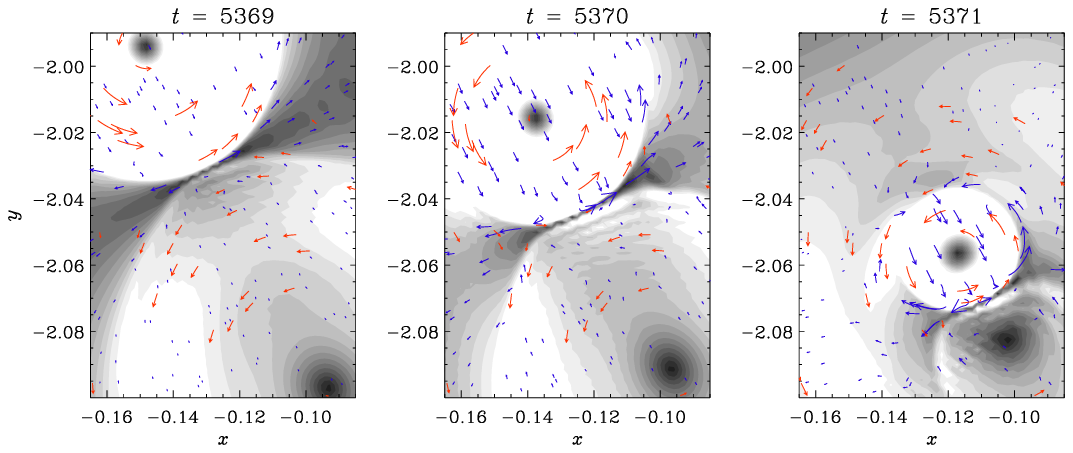}
\end{center}\caption{
Zoom-in on the merger event marked with the black frame in \Fig{p512_com}(b), which is still twice as big as the three frames shown here.
The three times are marked in \Fig{p512_com}(a) by a solid and two dotted lines.
The mesh resolution is $\delta x=2\pi/4096\approx0.0015$.
}\label{p_select_cont}\end{figure*}

\begin{figure*}[t!]\begin{center}
\includegraphics[width=\textwidth]{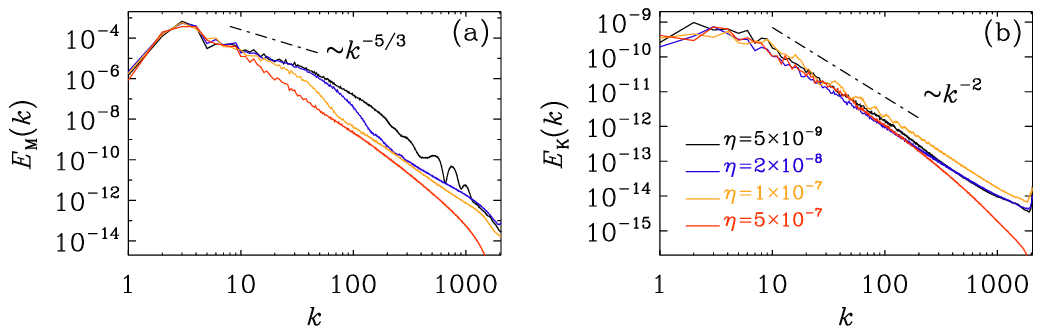}
\end{center}\caption[]{
Comparison of (a) magnetic and (b) kinetic energy spectra 
for Runs~D1 ($\eta=5\times10^{-9}$, black), D2 ($2\times10^{-8}$, blue), D3 ($10^{-7}$, orange), and D4 ($5\times10^{-7}$, red).
The dashed-dotted lines have slopes $-5/3$ and $-2$.
}\label{fig:ppower_comp_visc}\end{figure*}

\subsection{Reconnection and island mergers in the FSR}

\FFigs{p512_com}{p_select_cont} illustrate that the FSR evolution is governed by merging magnetic islands. 
\FFig{p_select_cont} shows the inflow and outflow velocity across a current sheet in between reconnecting islands. 
We find $\uout \sim \uin \sim \utva$ in our simulations so that the outflow velocity is in fact drag-limited and not Alfv\'enic.
This is expected since the scaling exponent of $b = 1/4$ rules out Alfv\'enic outflows. 

Our simulations cover $1 < \Rm < \Rm^{c}$ for which the Sweet--Parker reconnection picture predicts $b = 1/3$.
\FFig{p_select_cont} provides a snapshot of an island undergoing a merger event. 
It can be seen that the reconnecting region in between the islands is distinct from the thin elongated current sheets in Sweet--Parker reconnection.
Instead, thicker sheets of shorter length form in between the merging islands. 
Whether or not this is related to the formation of sharp structures found for ambipolar diffusion \cite{BZ94} is presently unclear.
Also, it is interesting to note that the morphology of reconnecting structures in \Fig{p512_com} is reminiscent of those in the Hall cascade \cite{BK26}.

Ref.~\cite{Bhat+21} similarly considers an inverse transfer of magnetic energy due to island mergers. 
In that work, the fluid is turbulent so that the island motion is Alfv\'enic and $\taued \approx \xiM/\vA$.
Reconnection between the islands occurs in the Sweet--Parker regime with Alfv\'enic outflow giving a reconnection timescale of $\taurecalf$, which is larger than $\taued$ for the Lundquist numbers they consider.
Therefore, they find that the bottleneck in island mergers is reconnection, which sets the decay timescale for the magnetic energy.
This is the basic picture put forth by Ref.~\cite{HS23} in which the decay time is the longer of the flux-delivery time and the reconnection time, i.e., $\tau = \max\{\taued, \taurec\}$.

Applying the merging island picture with Sweet--Parker reconnection from Ref.~\cite{Bhat+21} to the case of TVA-like flow in the FSR suggests a scaling exponent $b \neq 1/4$ for both Alfv\'enic and drag-limited outflow.
Since $b = 1/4$ is observed, and we are not in the plasmoid regime, reconnection must be able to keep up with the delivery of magnetic flux from the merging islands. 
This can be seen from \Fig{p_select_cont}, which shows that as islands coalesce, they do not deform and form thin sheets. 
Instead, they remain round, and a short and thick sheet is maintained between them. 
This is the crucial difference from Ref.~\cite{Bhat+21} for which reconnection is the bottleneck. 
If reconnection is the prohibitive timescale, the flux delivered by merging islands cannot be reconnected in time, which deforms the islands from their initial circular form.
A thin current sheet then develops with a length comparable to the island radius and therefore the characteristic size of magnetic structures themselves, i.e. $L \sim \xiM$. 
If instead, reconnection is capable of keeping up with the delivered flux, as in our runs, the sheets maintain a shorter length and the islands do not significantly deform from their circular structure. 
Since reconnection is not the bottleneck for the TVA-like delivery of flux in the FSR, the decay timescale is $\tau \sim \tau_\alpha$ and $b = 1/4$ is obtained.

\subsection{Bursty island mergers}

It is noteworthy that the velocity is bursty in time.
We see this already from the time series of the kinetic energy dissipation $\epsK$ in the inset of \Fig{p512_com}, but it is also clear from high-cadence animations of the velocity spectra\footnote{
\url{https://norlx65.nordita.org/~brandenb/projects/TurbScl_lowRe/run_directories/k20del2bc_k4_Pm1_4096d_damp10_5350/k20del2bc_k4_Pm1_4096d_damp10_5350.mp4}}.

Island merger events tend to be rather violent and may cause numerical ringing seen in the zoom-ins of \Fig{p_select_cont}.
We therefore investigated whether there are any systematic changes in the results as we increase $\nu$ and $\eta$ (Runs~D1--D4).
\FFig{fig:ppower_comp_visc} shows magnetic and kinetic energy spectra for these runs.
It turns out that the magnetic field obeys an approximate $k^{-5/3}$ scaling over a short range that becomes more extended as $\nu$ and $\eta$ decrease.
For all four runs, however, the kinetic energy spectrum obeys the same approximate $k^{-2}$ scaling.

This could be compatible with the occurrence of shocks, which is also suggestive of the $\sim k^{-2}$ spectra \cite{Kadomtsev+Petviashvili73} seen in the kinetic energy in \Fig{fig:ppower_comp_visc}.
Looking at the visualization of the velocity vectors in \Fig{p_select_cont}, one sees sudden directional changes of the velocity.
This change is between the inflow of the velocity which is orthogonal to the reconnecting current sheet and the outflow velocity along the current sheet.
This is different from conventional shocks where the velocity magnitude shows sudden changes,
but may nevertheless give rise to a $k^{-2}$ spectrum. 

\begin{figure*}[t!]\begin{center}
\includegraphics[width=\columnwidth]{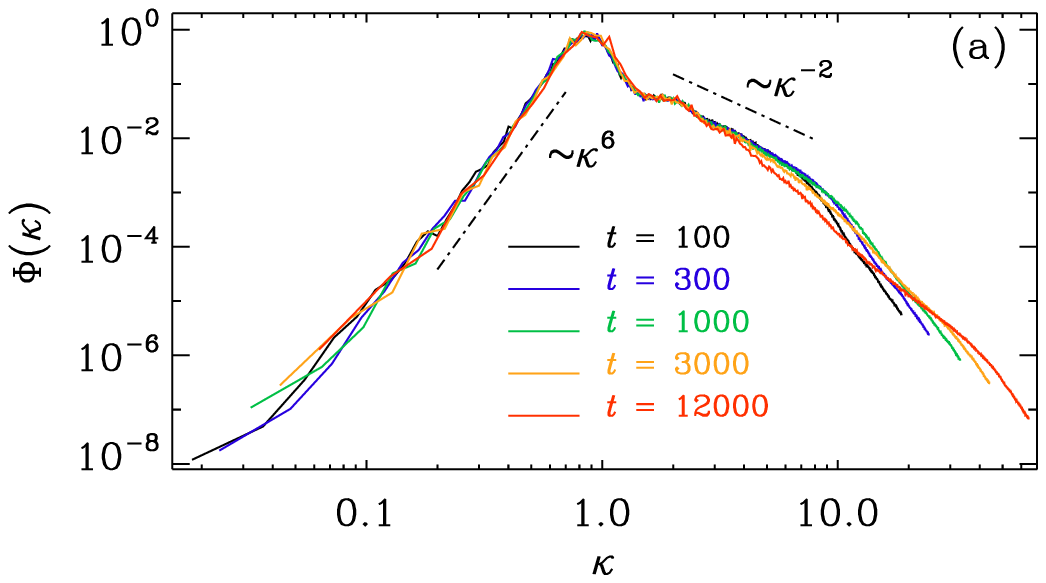}
\includegraphics[width=\columnwidth]{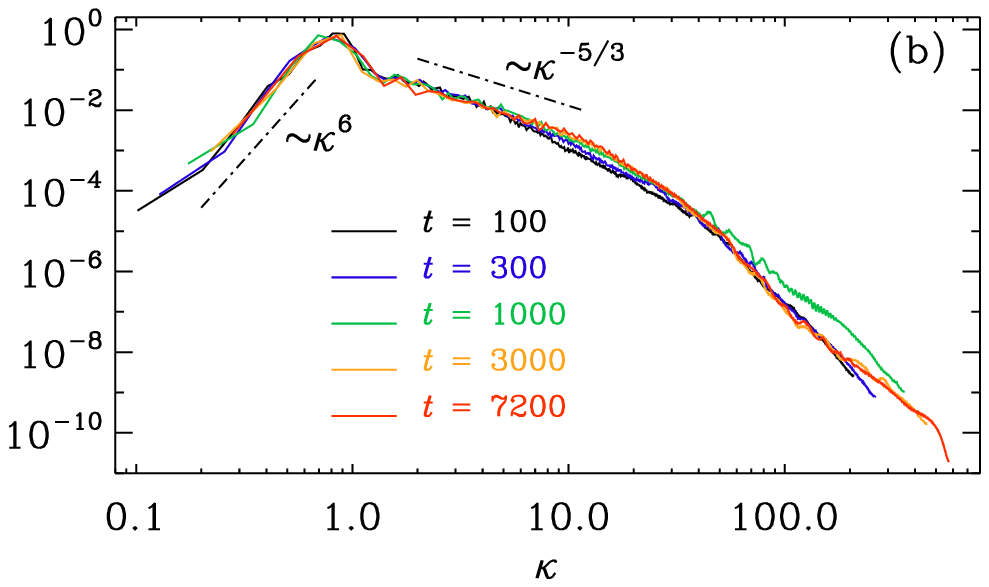}
\end{center}\caption[]{
Collapsed spectra for Runs~C1 (left) and D1 (right) for times $t=100$ (black), 300 (blue), 1000 (green), 3000 (orange), and (a) 12000 or (b) 7200 (both red).
}\label{fig:ppower_self}\end{figure*}

The bursty nature of the velocity is due to individual island merger events.
\FFig{p512_com} shows the evolution of the kinetic and magnetic energy dissipation rates during an island merger. 
As two islands approach each other, the attractive force between them strengthens and the islands accelerate, causing a sharp increase in the kinetic energy density. 
After the merger, the larger island relaxes and its speed drops rapidly.

\subsection{Self-similarity in the FSR}

Inversely cascading magnetic fields tend to have energy spectra that collapse on top of each other when plotting the spectral energy density versus $\kappa\equiv k\xiM(t)$
and scaling its amplitude by $\xiM^\beta(t)$ \cite{CHB01,BK17}, where $\beta=1$ in the present 2D case.
If the spectra do collapse, they are indeed self-similar and give an approximately universal function
\begin{equation}
\Phi(\kappa)=\xiM(t)\,\EM(k,t)/\rho_0 I_\mathrm{A},
\end{equation}
where the normalization by the anastrophy makes the right-hand side nondimensional.
We discuss the potential implications of self-similar spectra for the FSR and compressible MHD near the time of recombination in \App{app:self-sim}.
The collapse is shown in \Fig{fig:ppower_self} for Runs~C1 and D1, whose only differences are the simulation resolution and the value of $k_0$
and thereby the values of $\Lu$ and $\Rey$; see \Tab{Tsummary}.
We see that both runs are indeed approximately self-similar and the shapes approximately the same.

Both runs show a rather steep $\kappa^6$ subinertial range.
For Run~D1, there is also a clear $\kappa^{-5/3}$ inertial range, indicative of a forward cascade.
For Run~C1, where $\Lu$ and $\Rey$ are smaller, the slope 
is a bit steeper and closer to $\kappa^{-2}$.
Interestingly, for Run~D1, the last time (shown in red in \Fig{fig:ppower_self}) approaches the $\kappa^{-5/3}$ slope more closely, while for Run~C1,
the last times show an even stronger fall-off, which is due to the small value of $\Lu$.

\begin{figure*}[t!]\begin{center}
\includegraphics[width=\textwidth]{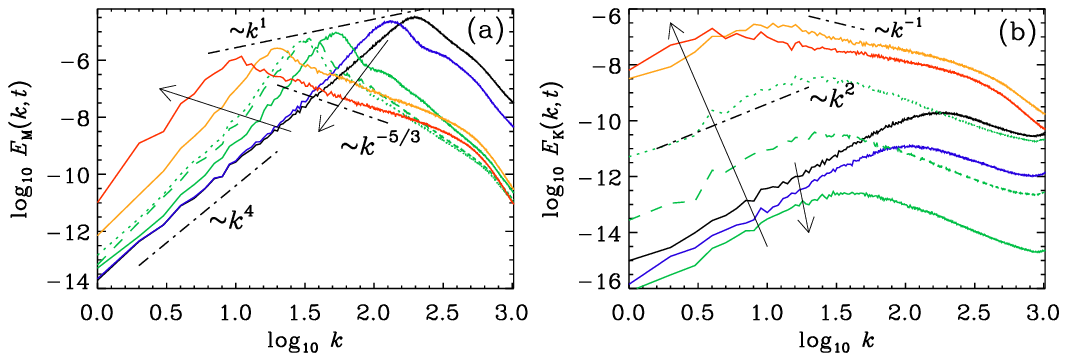}
\end{center}\caption{
(a) Magnetic energy spectra and (b) kinetic energy spectra showing the recovery of spectral kinetic energy for Run~C3$'$.
$\alpha$ decreases linearly from $10^3$ at $t = 100$ to zero at $t = 10^4$ and remains
zero thereafter. The spectra are shown at $t=5$ (black), 100 (blue), 5000 (solid green), 9950 (dashed green), 10090 (dotted green), 10130 (orange), and 10280 (red).
}\label{pinvcasc_lines_k200del2bc_k4_Pm1_2048d_damp1000_lindec}\end{figure*}

\subsection{Recovery of turbulence after FSR}

In \Fig{fig:pcomp_tau}, we have seen that a modified 1/4 scaling emerges in the FSR.
After recombination, however, the photon drag falls rapidly and the gas is subject to ordinary viscosity from the collisions between neutrals and Hubble drag.
Since the primordial magnetic field survived the entire time, turbulent motions can now recover \cite{Banerjee_2004}.
This is demonstrated in \Fig{pinvcasc_lines_k200del2bc_k4_Pm1_2048d_damp1000_lindec}, where we show $\EM(k,t)$ and $\EK(k,t)$ for Run~C3$'$ at different times.
In this variant of Run~C3, $\alpha$ is made time dependent in such a way that between $t=100$ and $t=10^4$, it decreases linearly from its original value of $\alpha=10^3$ to zero.
In that way, we can model the recovery of turbulence and the re-establishment of a turbulent velocity spectrum.

We see that at all times, $\EM(k,t)$ evolves underneath a $k^1$ envelope toward smaller $k$, as expected for anastrophy conservation.
The kinetic energy spectra continue to decay until $t$=9950.
Starting with $t$=10,090, however, $\EK(k,t)$ begins to rise with the peak being at $k=10^{1.5}$, which is also where $\EM(k,t)$ peaks.
By $t$=10,130 and 10,280, a developed turbulence spectrum begins to emerge.
However, the inertial range slope is shallower than expected for Kolmogorov-type turbulence.
This could be a transient, but it might also indicate poor numerical resolution.
The peak wave number of $\EK(k,t)$ is now below that of $\EM(k,t)$.

\section{Conclusions}
\label{Conclusions}

Our present work has revealed that inverse cascading is a rather robust phenomenon that persists even at Reynolds numbers below unity
and also in the presence of photon damping.
However, there are two important restrictions.
First, turbulent eddies can only grow when there is enough time.
In other words, $t/\taued$ must be at least unity.
This can be violated because large photon viscosity in the TCR or strong photon drag in the FSR can significantly reduce $\urms$.
In the TCR, the increasing mean free path of the photons inhibits any further inverse cascading once $\Rey \approx 1$ because there is not enough time for the fluid to undergo a turnover time.
However, as shown in the bottom panel of \Fig{lambda_ell_s}, PMFs generated by standard model phase transitions in the early Universe undergo many turnover times
between the time when the field enters the FSR and the time of recombination when the field returns to a turbulent state. 
Therefore, we expect that the evolution in the FSR will, after a brief transient, be governed by an asymptotic self-similar evolution with a scaling exponent that can be derived using the relevant conserved MHD quantity and the field's decay timescale.

While a relatively large photon viscosity does not change the cascade law compared to the nearly inviscid case, this is different for photon
damping, which can lead to a different decay law, where the exponent changes from 1/2 to 1/4 in 2D.
Similar changes also occur for 3D turbulence without net helicity (see \App{2p5D_and_3D}). 

We have shown that for 2D simulations with large photon drag, the inverse cascade proceeds via magnetic island mergers.
In contrast to Ref.~\cite{ZBLU19}, which considered island mergers in turbulent fluid flows and a decay time set by Sweet--Parker reconnection,
the drag-limited flows that we have simulated and which are meant to be indicative of realistic fluid motion in the FSR do not form thin current sheets between merging islands.
Instead, the reconnection rate can keep up with the flux delivered by the merging islands so that the sheets that form are relatively shorter and thicker than Sweet--Parker sheets.
The decay timescale is then set by the macroscopic motion of the islands which flow inward with velocities similar to the TVA giving rise to the observed 1/4 scaling exponent.

These results are an important step towards a complete account of PMF evolution to and through recombination. 
In future studies, we plan to implement additional 3D simulations and consider realistic compressible MHD schemes that can provide an accurate account of the density perturbations that are sourced by PMFs in the FSR. 

\vspace{5mm}

\noindent\textbf{Data availability.}
The source code used for the simulations of this study, the {\sc Pencil Code} \citep{PC},
is freely available on \url{https://github.com/pencil-code/} with its latest developments.
The DOI of the code is https://doi.org/10.5281/zenodo.2315093.
The simulation setups and corresponding data are freely available on
\href{https://doi.org/10.5281/zenodo.25539208}{DOI:10.5281/zenodo.25539208}, as well as on
\href{https://norlx65.nordita.org/~brandenb/projects/TurbScl\_lowRe}{norlx65.nordita.org/~brandenb/projects/TurbScl\_lowRe}.

\vspace{5mm}

\noindent\textbf{Acknowledgements.}
We acknowledge inspiring discussions with the participants of the programs on ``Turbulence in Astrophysical Environments'' at the Kavli Institute for Theoretical Physics in Santa Barbara in January--March 2024
(supported through the National Science Foundation under Grant No.\ NSF PHY-2309135),
and the program ``Generation, Evolution, and Observations of Cosmological Magnetic Fields" at the Bernoulli Center in April--June 2024, where this project was started.
J.S.\ acknowledges the use of generative AI tools from Anthropic and OpenAI to perform literature searches, better understand the physics of reconnection, and assist with the making of \Fig{lambda_ell_s}.
A.B.\ was supported in part by the European Research Council through the ERC Synergy Grant COSMOMAG under grant No.\ 101224803,
the Swedish Research Council (Vetenskapsr{\aa}det) under grant No.\ 2025-05957,
the National Science Foundation under grant Nos.\ NSF AST-2307698, AST-2408411, and NASA Award 80NSSC22K0825.
We thank the Swedish National Allocations Committee for providing computing resources at the Center for Parallel Computers
at the Royal Institute of Technology in Stockholm and the National Supercomputer Centre (NSC) at Link\"oping.

\appendix

\section{Decay laws in 3D}
\label{2p5D_and_3D}

\begin{figure}[t!]\begin{center}
\includegraphics[width=\columnwidth]{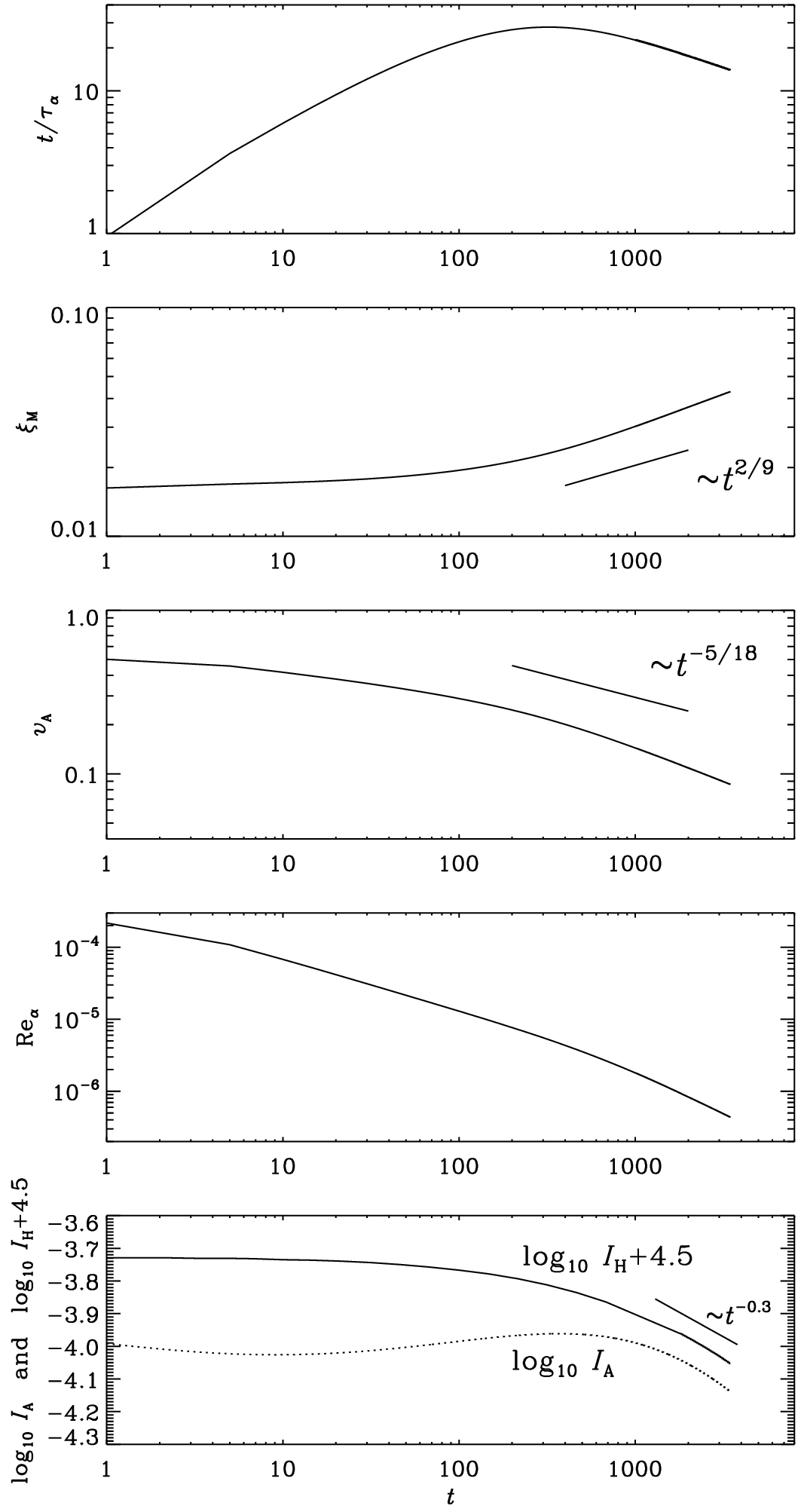}
\end{center}\caption[]{
$t/\tau_\alpha(t)$, $\xiM(t)$, $\vA(t)$, $\Rey_\alpha(t)$, as well as $I_\mathrm{H}(t)$ (solid line) and $I_\mathrm{A}(t)$ (dotted line) for Run~E in 3D with $\alpha=10^3$.
The $I_\mathrm{H}(t)$ line has been shifted to facilitate comparison with
$I_\mathrm{A}(t)$; the conservation quality of both degrades approximately
like $t^{-0.3}$.
}\label{fig:pcomp_tau_3d}\end{figure}

\subsection{Helical and nonhelical decay in 3D}

In \Sec{InverseCascading}, we presented the decay laws for $\xiM$ and $\vA$ for the 2D case when the anastrophy is conserved.
This is not applicable to 3D, when the local magnetic helicity density is nonvanishing (even if it vanishes on average).
In that case, the Hosking integral $I_\mathrm{H}$ is conserved;
\Fig{fig:pcomp_tau_3d} is the 3D version of \Fig{fig:pcomp_tau_nu}.
It characterizes the magnetic helicity fluctuations \citep{HS21, Zhou+22} and has dimensions of $\cm^{9}\s^{-4}$.
Therefore, instead of \Eqs{xiM}{EEM}, we now have
\begin{eqnarray}
\xiM(t)&\approx& C_\xi^\mathrm{H} I_\mathrm{H}^{1/9}\,\left(t_0^\mathrm{H}+t\right)^{4/9}, \label{xiMH} \\
\vA(t) &\approx& C_{\vA}^\mathrm{H} I_\mathrm{H}^{1/9}\,\left(t_0^\mathrm{H}+t\right)^{-5/9}, \label{EEMH}
\end{eqnarray}
where $t_0^\mathrm{H}$ is the corresponding offset time.
This should be compared with the case when the average of the magnetic helicity density, $I_\mathrm{M}$, is nonvanishing.
It has dimensions of $\cm^{3}\s^{-2}$ and in that case, we have
\begin{eqnarray}
\xiM(t)&\approx& C_\xi^\mathrm{M} I_\mathrm{M}^{1/3}\,\left(t_0^\mathrm{M}+t\right)^{2/3}, \label{xiMM} \\
\vA(t) &\approx& C_{\vA}^\mathrm{M} I_\mathrm{M}^{1/3}\,\left(t_0^\mathrm{M}+t\right)^{-1/3}. \label{EEMM}
\end{eqnarray}
The transition from one to the other decay law depends on the relative strengths of $I_\mathrm{H}$ and $I_\mathrm{M}$,
and the values of the nondimensional coefficients $C_\xi^\mathrm{H}\approx0.14$, $C_\xi^\mathrm{M}\approx0.12$, and $C_{\vA}^\mathrm{H}\approx C_{\vA}^\mathrm{M}\approx4.0$;
see Eqs.~(3.8) and (3.9) of \cite{BB25}.

Ref.~\cite{BNV24} found $C_\xi\approx0.13$ and $C_\mathcal{E}\approx15$ for their cases of 2D decay MHD,
and \cite{BYW25} have compared earlier results for the corresponding 3D cases,
where either the mean magnetic helicity density or the Hosking integral is conserved; see \App{2p5D_and_3D} for the corresponding decay laws.
A similarity of the coefficients across different applications might lend support to the idea that these coefficients are universal constants.

\subsection{Hosking integral in the FSR}
\label{alpHosking}

In 3D without net magnetic helicity, the Hosking integral is conserved, i.e., $I_\mathrm{H}\approx\const\approx C_\mathrm{H} \vA^4\xiM^5$,
where $C_\mathrm{H}=O(3000)$ is a nondimensional number \cite{Zhou+22,BB25}, and we can write
\begin{equation}
\bra{(\JJ\times\BB)^2}/\alpha\rho_0^2 \approx \left. \vA^4/\alpha\epsT^2\xiM^2\approx\vA^{28/5} C_\mathrm{H}^{2/5}\right/\alpha \epsT^2 I_\mathrm{H}^{2/5}.
\label{JxB2}
\end{equation}
Integrating \Eq{dEEMdt}, again for $\rho\approx\rho_0$, yields
\begin{equation}
\vA(t)\approx (5\alpha \epsT^2/18)^{5/18} (I_\mathrm{H}/C_\mathrm{H})^{1/9} \,\left(t_0+t\right)^{-5/18},
\label{EEMHosking}
\end{equation}
where $t_0=(5\alpha \epsT^2/18) \, (I_\mathrm{H}/C_\mathrm{H})^{2/5} \vAz^{-18/5}$.
Conversely, using $\xiM\approx (I_\mathrm{H}/C_\mathrm{H})^{1/5}\vA^{-4/5}$, we find
\begin{equation}
\xiM(t)\approx (5\alpha\epsT^2/18)^{-4/18} \, (I_\mathrm{H}/C_\mathrm{H})^{1/9} \,\left(t_0+t\right)^{2/9}.
\label{xiMHosking}
\end{equation}

To compare this scaling with simulations, we have performed a 3D run with $\alpha=10^3$ (Run~E in \Tab{Tsummary}).
In \Fig{fig:pcomp_tau_3d}, we show $t/\tau_\alpha(t)$, $\xiM(t)$, $\vA(t)$, $\Rey_\alpha(t)$, as well as $I_\mathrm{H}(t)$ and $I_\mathrm{A}(t)$ for this case.
In 3D, $I_\mathrm{A}(t)$ is not expected to be conserved, but see
Refs.~\cite{DAB24,AB26} for an alternative viewpoint.
We see that the $\xiM\propto t^{2/9}$ and $\vA\propto t^{-5/18}$ scalings are reasonably well borne out by the simulations,
although at late times, $\vA(t)$ seems to change to a slightly steeper decay.
As expected, $t/\tau_\alpha$ is large enough (here nearly 30) to warrant this new scaling law, while $\Rey_\alpha$ is well below unity.
Both $I_\mathrm{H}(t)$ and $I_\mathrm{A}(t)$ vary only little.

Neither $I_\mathrm{H}(t)$ nor $I_\mathrm{A}(t)$ are perfectly conserved,
and have previously been found to decay like power laws \cite{BNV24,Isochrone26}.
In the present case, we find that the conservation quality of both terms degrades approximately like $t^{-0.3}$, which is in the expected range.

\section{Self-similarity at low Reynolds number}
\label{app:self-sim}

As discussed above, the velocity field is linearly related to the Lorentz force at low Reynolds number. 
Symbolically, substituting this into the induction equation gives $\dot{B} \sim B^3$ and consequently $d \langle B^2 \rangle/ dt \sim \langle B^4 \rangle$. 
The conservation laws suggest that the magnetic spectrum evolves self-similarly, and in the 3D case, that the projected component of $\langle B^4 \rangle$ which enters the Hosking integral is conserved as well. 
From the induction equation, the time derivative of a magnetic moment $\langle B^n \rangle$ is related to a projected component of $\langle B^{n+2} \rangle$.
This suggests that the self-similarity of the power spectrum induces self-similarity in the magnetic field's higher point statistics. 

This is of particular importance for considering the clumping factors that PMFs induce, since from the continuity equation, they are driven by $\langle B^4\rangle$. 
To ensure an accurate clumping history, it is therefore important to ensure that sufficiently many eddy turnover times are simulated so that the field reaches its asymptotic self-similar state. 
In future studies, we plan to revisit this matter in compressible simulations to determine whether the statistics of density fluctuations can be understood using the conserved MHD quantities and their associated scaling laws. 

\bibliography{refs}
 
\end{document}